\pdfoutput=1
\documentclass[letterpaper]{article}
\usepackage{aaai2027}
\nocopyright
\usepackage[hyphens]{url}
\usepackage{graphicx}
\usepackage{natbib}
\usepackage{caption}
\usepackage{amsmath}
\usepackage{amssymb}
\usepackage{booktabs}
\usepackage{array}
\usepackage{pifont}
\newcommand{\cmark}{\ding{51}}
\newcommand{\xmark}{\ding{55}}
\newcommand{\benchmark}{SWE-OpenHarmony}
\newcommand{\tool}{HomeTrans}
\newcommand{\artifactstatement}{The benchmark, evaluators, gold implementations, and reproducibility records are available at \url{https://github.com/SMAT-Lab/SWE-OpenHarmony} and \url{https://huggingface.co/datasets/mathieu123/SWE-OpenHarmony}, and the \tool{} construction code is available at \url{https://gitcode.com/SMAT/HomeTrans}.}

\title{\benchmark{}: Benchmarking AI Coding Agents for Implementing OpenHarmony Apps}

\author{Zhihao Lin\textsuperscript{\rm 1}\footnotemark[2]\setcounter{footnote}{3}\thanks{Work done during internship at Huawei.}, Han Hu\textsuperscript{\rm 2}\setcounter{footnote}{1}\thanks{Equal contribution.}\thanks{Project leader.}\setcounter{footnote}{0}, Mingyi Zhou\textsuperscript{\rm 1}, Yue Li\textsuperscript{\rm 1}, Kui Liu\textsuperscript{\rm 3}, Gang Fan\textsuperscript{\rm 2}, Li Li\textsuperscript{\rm 1}\thanks{Corresponding author: lilicoding@ieee.org.}}
\affiliations{\textsuperscript{\rm 1}Beihang University\\
\textsuperscript{\rm 2}Huawei Hong Kong Research Center\\
\textsuperscript{\rm 3}Huawei Technologies Ltd.}

\begin{document}
\maketitle

\begin{abstract}
Benchmarks on mature mobile platforms can recover executable tasks from applications and development histories. Emerging platforms often lack these histories, yet each application task requires a runnable scaffold, an agent-visible behavioral contract, device-executable tests, and a verified implementation. We call this linked set a task package and its contract the public Spec. Building it is costly because correctness must be exercised through device-level GUI workflows. We present \tool{}, a cross-ecosystem benchmark-construction protocol that transfers Android source and runtime evidence into target-native OpenHarmony task packages. Its four phases align the UI, extract functional points and requirements, generate Hypium tests, and use test-driven development to construct a UI Base, public Spec, evaluator, and gold implementation. A task is admitted only when every functional-point test reaches its target control, passes on gold, and fails behaviorally on the UI Base. Using \tool{}, we construct the \benchmark{} dataset: 70 Specs, seven UI Bases, and 301 functional points. Source tracing links every Spec to Android evidence, and one author and an independent developer separately judged all 70 authentic and reasonable. Across 560 runs of four models and two coding agents, 24.2\% of functional points pass and 8.9\% of Specs are fully resolved; the best pairing reaches 37.5\% and 15.7\%, respectively. Of 521 edited projects, 510 compile, yet 460 remain functionally incomplete, exposing a substantial gap between buildability and behavioral implementation.
\end{abstract}

\section{Introduction}

Application-level benchmarks evaluate long-horizon coding tasks that combine code changes, GUI interaction, and persistent state. On mature mobile platforms such as Android and iOS, recent benchmarks derive tasks from existing applications, GUI repositories, product requirements, and industrial development histories, recovering the associated implementations or evaluation assets \citep{ran2026appforge,peng2026playcoder,tian2026swebenchmobile}.

An executable application benchmark requires a complete task package: a runnable UI Base, a public Spec, a device-executable evaluator, and a verified implementation. The public Spec is the agent-visible behavioral contract, stating required user actions and observable outcomes without prescribing internal code structure. The evaluator must build, install, and launch the application, exercise its UI workflow on a device or emulator, and inspect the resulting state or external effects. Constructing a task package from scratch therefore requires dynamic execution and behavior-sensitive acceptance tests.

This creates a benchmark-construction boundary between mature and emerging ecosystems. Repository-level benchmarks such as SWE-bench recover task packages from resolved issues, snapshots, regression tests, and patches \citep{jimenez2024swebench}; other methods extract tasks from target-side implementations and development records \citep{vergopoulos2025automated,zhou2026featurebench,badertdinov2025swerebench}. Cross-platform methods can supply a translated interface. When an ecosystem lacks linked requirements, implementations, and regression tests, neither route supplies the behavioral contract, executable evaluator, and verified target solution. The bottleneck is therefore not source-code volume alone, but the availability of these linked behavioral assets.

OpenHarmony provides a concrete setting for this construction problem. Huawei reported more than 380,000 HarmonyOS applications and services in June 2026 \citep{huawei2026harmonyos7}, while a January 2026 crawl identified 1,577 unique ArkTS repositories across GitHub and Gitee \citep{he2026arktscodesearch}. Research on OpenHarmony has established analysis, testing, and repair infrastructure, including a learned repair system for OpenHarmony applications~\citep{lin2025haprepair}, and OpenHarmony Bench evaluates end-to-end coding-agent development on target-side ArkTS projects~\citep{li2026openharmonybench}. Our construction problem concerns the preceding task-supply step when reusable target-side histories and implementations are limited. Many public applications are also incomplete, toy applications, or library demonstrations \citep{li2023openharmonyroadmap}. Commercial application demand has thus outpaced the supply of mature public projects for mining complete behavioral tasks, and repeated use of this pool increases target-implementation exposure risk \citep{badertdinov2025swerebench,aleithan2024swebenchplus}.

The same cold-start pressure appears in adjacent platform ecosystems. For example, recent work studies how to adapt code models to Cangjie, a low-resource programming language, by using limited ecosystem-specific data~\citep{lin2026cangjie}. Our focus is complementary: we construct executable application tasks whose target-side behavior can be evaluated even when the target ecosystem lacks a comparable history of feature implementations and tests.

Mature applications in another ecosystem offer a source of task semantics when target-side histories are limited. Their source code and runtime behavior expose interface actions, state transitions, persistence, navigation, validation, and external effects. Cross-ecosystem task synthesis can transfer this evidence into a target interaction surface and public Spec, then construct target-native tests and a verified implementation. Source behavior defines what the application should do; the target package defines how an agent is evaluated.

\begin{figure*}[t]
  \centering
  \includegraphics[width=\textwidth]{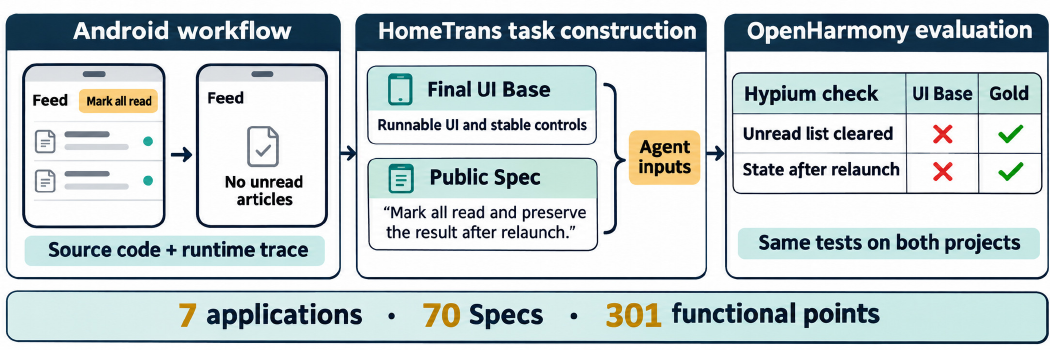}
  \caption{\tool{} constructs an OpenHarmony task package from Android source and runtime evidence. The schematic Feeder workflow illustrates the agent inputs and two of its behavioral checks.}
  \label{fig:motivation}
\end{figure*}

We introduce \tool{}, a four-phase cross-ecosystem protocol that synthesizes complete behavior-level tasks without a pre-existing OpenHarmony answer: UI alignment, requirement generation, test-case generation, and test-driven implementation. From Android source and runtime evidence, it constructs the OpenHarmony UI Base, public Spec, Hypium evaluator, and verified gold implementation. The same artifact interfaces and admission checks are applied across workflows, turning one-off task authoring into a repeatable construction process. Interface, navigation, and selector revisions identified during implementation are incorporated into the UI Base. The newly constructed target-side artifacts were kept private before evaluation.

\tool{} admits tasks through two checks. Source-application grounding traces every Spec to Android source and runtime evidence. Evaluator verifiability links each functional point to a behavior-sensitive Hypium method and requires every mapped method to fail behaviorally on the UI Base and pass on gold. Together, these checks connect an observed source workflow to an executable target-side task while allowing target-native implementation choices.

Applying this protocol yields \benchmark{}: 70 Specs from seven Android applications and seven corresponding UI Bases, with ten separately evaluated Specs per application and 301 functional points. One author and a mobile-application developer uninvolved in construction separately reviewed each released Spec against its supporting evidence and judged it authentic and reasonable. We evaluate four models with OpenCode~\citep{opencode2026} and Pi~\citep{pi2026}; each pairing implements the functionality specified by a public Spec from the final UI Base. Overall, 24.2\% of functional points pass, and 8.9\% of Specs are fully resolved; the best pairing reaches 113/301 functional points (37.5\%) and fully resolves 11/70 Specs (15.7\%). Results for the same model also differ between OpenCode and Pi.

This work makes three contributions:
\begin{itemize}
  \item We formulate cross-ecosystem task synthesis for constructing integrated application-level task packages that link a runnable target scaffold, public behavioral Spec, executable evaluator, and verified implementation.
  \item We develop \tool{}, a four-phase Android-to-OpenHarmony protocol that transfers the UI interaction surface, functional points, behavioral requirements, and device-executable tests from source evidence into target-native tasks, with source grounding and point-level gold-pass/Base-fail admission.
  \item We release \benchmark{} with 70 executable Specs across seven application clusters and 301 functional points, and evaluate four models with OpenCode and Pi. The results quantify the gap between compiled patches and complete behavior. \artifactstatement
\end{itemize}

\section{Related Work}

\subsection{Executable Coding-Agent Benchmarks}

\begin{table*}[!t]
  \centering
  \caption{Construction properties of executable benchmark designs. New target columns mark artifacts constructed for the benchmark; behavioral validation executes functional outcomes beyond build or visual checks. \cmark{} and \xmark{} denote presence and absence.}
  \label{tab:construction-comparison}
  \small
  \setlength{\tabcolsep}{5pt}
  \begin{tabular}{lcccccc}
    \toprule
    Benchmark & \shortstack{Existing target\\implementation} & \shortstack{Cross-ecosystem\\source behavior} & \shortstack{New target\\scaffold} & \shortstack{New target\\evaluator} & \shortstack{New target\\gold} & \shortstack{Behavioral\\validation} \\
    \midrule
    SetUpAgent & \cmark & \xmark & \xmark & \xmark & \xmark & \cmark \\
    SWE-rebench & \cmark & \xmark & \xmark & \xmark & \xmark & \cmark \\
    FeatureBench & \cmark & \xmark & \xmark & \xmark & \xmark & \cmark \\
    AppForge & \cmark & \xmark & \xmark & \cmark & \xmark & \cmark \\
    PlayEval & \cmark & \xmark & \xmark & \cmark & \xmark & \cmark \\
    SWE-Bench Mobile & \cmark & \xmark & \xmark & \cmark & \xmark & \xmark \\
    \textbf{\tool{}} & \xmark & \cmark & \cmark & \cmark & \cmark & \cmark \\
    \bottomrule
  \end{tabular}
\end{table*}

SWE-bench established issue resolution in real repositories \citep{jimenez2024swebench}. SetUpAgent reconstructs historical execution environments, FeatureBench extracts feature-development tasks by tracing implementations and dependencies, and SWE-rebench continuously collects fresh executable tasks \citep{vergopoulos2025automated,zhou2026featurebench,badertdinov2025swerebench}. These methods address environment reconstruction, feature-task extraction, and benchmark freshness, respectively. Their task packages are assembled from reusable target-side repositories, implementations, tests, or development histories.

Recent benchmarks also evaluate longer-horizon application development. AppForge derives specifications and interaction tests from existing Android applications \citep{ran2026appforge}; PlayEval evaluates reimplemented behavior in existing GUI repositories \citep{peng2026playcoder}; and SWE-Bench Mobile combines product requirements, design artifacts, and an industrial iOS codebase \citep{tian2026swebenchmobile}. All begin with an implementation or repository in the evaluated target ecosystem. Table~\ref{tab:construction-comparison} contrasts these starting artifacts with \tool{}, which synthesizes the target scaffold, Spec, evaluator, and gold from mature source-ecosystem behavior.

Other benchmarks extend evaluation through multimodal context and generated tests \citep{yang2025swebenchmm,mundler2024swtbench}, mobile, interface, and repository construction \citep{son2026androidbuild,fakorede2026mobiledev,lin2025webuibench,liu2026webcoderbench,peng2026repogenesis}, and executable application environments \citep{trivedi2024appworld,rawles2024androidworld}. Pairwise GUI datasets and automated phone-to-TV mapping further show how interface behavior and adaptive layouts can be transferred across device settings \citep{hu2023papt,hu2024phonetotv}. \tool{} uses a different construction unit: one source workflow becomes a target-native interaction surface, behavioral contract, executable oracle, and verified solution.

\subsection{OpenHarmony and Cross-Ecosystem Construction}

OpenHarmony-specific work covers program analysis, GUI testing, and code intelligence. ArkAnalyzer and HapFlow support ArkTS static and taint analysis \citep{chen2025arkanalyzer,chen2026hapflow}, while model-based GUI testing and HapTest provide target-native dynamic analysis \citep{chen2024harmonyguittest,liu2025haptest}. Deep-link-integrated GUI exploration also demonstrates how broader runtime coverage can expose behavior that shallow interaction traces miss \citep{hu2024delm}. Existing work evaluates ArkTS retrieval, generation, repository completion, and repair \citep{he2026arktscodesearch,erkus2026arktsgeneration,wang2026arkrepobench,lin2025haprepair,xie2026arkeval}, and transfers high-resource-language knowledge to low-resource Cangjie completion \citep{lin2026cangjie}. These studies show that target-language code intelligence can be built even when an ecosystem is young, while their tasks still begin with existing target-language code or issues.

OpenHarmony Bench is the closest target-side application benchmark. It evaluates feature requests, structured specifications, and bug fixes in existing ArkTS projects through build, installation, and device-level behavioral checks \citep{li2026openharmonybench}. SWE-OpenHarmony complements this setting by studying how such executable target-native tasks can be constructed when the target ecosystem does not yet provide enough linked implementations, requirements, and tests for direct mining.

Cross-platform UI generation and migration provide starting artifacts for UI Base construction. DeclarUI generates declarative UI code and models inter-page relationships, evaluating visual fidelity, compilation, and page-transition coverage \citep{zhou2024declarui}. UITrans translates Android projects and interaction structures \citep{gong2024uitrans}, while ArkTrans evaluates file-level UI translation through compilation and visual fidelity \citep{zheng2026arktrans}. These methods establish interface structure or translated code. A benchmark task also needs a runnable interaction surface with stable selectors, a behavioral Spec, target-native tests, and a passing implementation. \tool{} uses UI conversion as its first stage, then transfers functional points into a public Spec and Hypium evaluator, constructs gold, and incorporates necessary interface revisions into the final UI Base.

The resulting benchmark evaluates an agent's ability to implement a public Spec from a runnable OpenHarmony UI Base. The required behavior may include state transitions, persistence, navigation effects, collection updates, input validation, and external behavior. Android source and runtime behavior support task construction and validation.

\section{Benchmark Construction and Validation}
\label{sec:method}

\subsection{Construction Protocol}

\tool{} maps an observed Android workflow to an integrated OpenHarmony task package. The public Spec is the agent-visible behavioral contract, recording the preconditions, user actions, and observable outcomes to implement. The UI Base is the runnable starting project. The Hypium evaluator executes the contract on an OpenHarmony device, and the gold implementation is a verified realization of the Spec used to validate that evaluator. \tool{} transfers the interaction surface, functional points and outcomes, and target-native tests into these artifacts. Hypium provides device interaction and assertions for OpenHarmony \citep{openharmonyhypium}. For each application, ten independently evaluated Specs share one UI Base and generally target distinct pages and workflows.

We decompose each Spec into functional points, the units used to measure partial task completion. Each functional point records a precondition, user action, observable outcome, optional persistent or external effect, fixture, and target control. We create a separate point only when its outcome can be exercised and asserted independently; multiple assertions over the same action and outcome remain within one point. Stable identifiers link each functional point to source evidence, target controls, Hypium actions, and assertions. A Spec is fully resolved when all of its functional points pass; otherwise, the passed points represent partial completion.

For each candidate workflow, we inspect the Android source code and exercise the source application through GUI interactions. Construction records the source revision or snapshot, executed actions, GUI trees, screenshots, state changes, and relevant callbacks, persistence, navigation, or external effects. Agent-assisted tracing links each candidate Spec and its functional points to this evidence and presents ambiguities for later human review.

Each Spec describes observable application behavior, allowing the OpenHarmony implementation to use the appropriate target-platform APIs. Workflows requiring unavailable accounts, unstable services, uncontrolled hardware, or ambiguous outcomes are excluded unless a deterministic fixture preserves their observable behavior.

\begin{figure*}[t]
  \centering
  \includegraphics[width=0.96\textwidth]{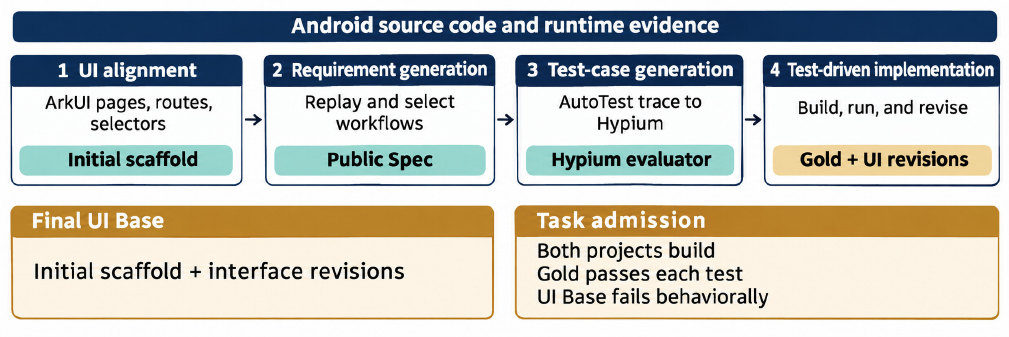}
  \caption{\tool{} constructs the UI Base, public Spec, Hypium evaluator, and gold implementation in four phases. Admission requires each mapped method to pass on gold and fail behaviorally on the UI Base.}
  \label{fig:construction}
\end{figure*}

Figure~\ref{fig:construction} summarizes the four construction phases and the artifacts produced by each. UI alignment creates an initial scaffold with the controls required by candidate workflows. Requirement generation expresses selected application behavior as a public Spec. Test-case generation maps the functional points to a Hypium evaluator. Test-driven implementation produces the gold implementation and identifies necessary interface revisions. \tool{} incorporates these revisions into the scaffold to form the final UI Base.

The construction process follows a human-supervised agent workflow in which we define the four phases and admission criteria, while Claude Code with Claude Opus 4.8 follows our workflow to perform the Android-to-OpenHarmony conversion and revise generated artifacts based on build and test feedback. We then review the resulting Specs, UI Bases, Hypium methods, and gold implementations, replay the corresponding workflows in the source and target applications, and admit outputs that satisfy the criteria below.

\paragraph{UI alignment.}
During UI alignment, \tool{} constructs ArkUI structures, resources, routes, dialogs, and empty states from Android pages and interaction paths. We use GPT-5.5 to visually compare corresponding Android and OpenHarmony pages and accept alignments without clear missing or misplaced UI elements. The scaffold must preserve candidate workflows, build, install, launch, support their navigation, and expose controls through stable selectors.

\paragraph{Requirement generation.}
During requirement generation, the construction agent extracts candidate Specs by reading the Android source code and confirming the corresponding runtime behavior through GUI interactions. We selected ten Specs per app from an estimated 15--30 candidates based on representativeness, clarity, and limited reliance on external data. The authors estimate 1--2 hours of elapsed construction time and about 30 minutes of human checking per Spec. Each public Spec records the user actions and observable outcomes to implement in OpenHarmony.

\paragraph{Test-case generation.}
During test-case generation, \tool{} first decomposes each Spec into its functional points and then uses AutoTest, its LLM-driven GUI testing component, to execute the corresponding workflow for each point on an OpenHarmony device and record screenshots, UI layouts, and action traces. We convert each recorded trace into a reproducible Hypium test method and encode the expected outcomes as assertions in that method. These assertions check the observable behavior described by the Spec, including persistence or cross-page effects when applicable.

After conversion, each Hypium method initializes its fixture, reaches the target control through the application UI, performs the specified action, and inspects the resulting application state or external effect. We reset the fixtures and application state between methods so that each method executes in isolation.

\paragraph{Test-driven implementation.}
During test-driven implementation, the construction agent implements each Spec with access to the Android source code and runtime behavior. It iterates through ArkTS checks, Hvigor builds, device execution, and feedback from the generated Hypium methods. When this process reveals missing controls, unsuitable component boundaries, navigation gaps, or unstable selectors, the pipeline revises the OpenHarmony interface and incorporates these revisions into the UI Base. The completed implementation becomes the gold version after it satisfies the Spec and passes all corresponding Hypium methods.

The final UI Base combines the aligned scaffold, the interface revisions identified during implementation, and the non-target infrastructure needed to reach the target workflows. Evaluated agents use this UI Base as the starting project for implementing a Spec. It also provides a common interaction surface, including routes and stable control identifiers. These identifiers form part of the task interface through which the corresponding Hypium evaluator invokes Spec-defined interactions. Because ArkUI often couples view structure with interaction logic, agents may revise both while preserving the target-control identifiers.

Each task preserves the observable Android workflow while allowing OpenHarmony-native choices for classes, APIs, architecture, and state organization. Gold provides one valid implementation. Evaluated agents may use a different internal structure as long as the result satisfies the Spec and passes the corresponding evaluator.

After construction, we apply an admission criterion to every functional point within each Spec. For a candidate Spec $b$, let $P_b$ denote its functional points, $G$ its gold implementation, $B$ the corresponding UI Base, and $T_{b,p}$ the Hypium method mapped to point $p\in P_b$. We admit the task only when both projects build successfully and every mapped method passes on gold but fails behaviorally on the UI Base:
\begin{equation}
\label{eq:admission}
\begin{aligned}
 \operatorname{Build}(G)&=\operatorname{Build}(B)=\mathrm{pass},\\
 \forall p\in P_b:\quad T_{b,p}(G)&=\mathrm{pass},\\
 \forall p\in P_b:\quad T_{b,p}(B)&=\mathrm{fail}_{\mathrm{behavior}}.
\end{aligned}
\end{equation}
The ten Specs that share the same UI Base for an application are admitted separately, and every functional point satisfies this criterion through its mapped Hypium method.

The 301 mapped methods form the \texttt{FAIL\_TO\_PASS} set: each reaches its target control, performs the interaction, fails its behavioral assertion on the UI Base, and passes on gold. \texttt{PASS\_TO\_PASS} tests normally preserve behavior already correct in a starting repository. Our UI Base is a newly constructed scaffold whose task contract contains no previously implemented target behavior; admission and method setup already check buildability, launch, navigation, and control reachability. We therefore define no separate \texttt{PASS\_TO\_PASS} set.

During evaluation, each agent--model pairing starts from the UI Base and implements the public Spec; its workspace also contains the manifest fields needed to run the task. The evaluator, grader outputs, logs, gold implementation, and answer-bearing Git history remain outside the agent workspace. We retain source evidence, test mappings, gold and UI Base outcomes, fixtures, and admission records for auditing.

\subsection{Benchmark Scope and Task Format}
\label{sec:dataset}

\benchmark{} contains 70 Specs from seven Android apps, with ten Specs sharing each of seven target-native UI Bases. Source apps have redistribution-compatible licenses and buildable codebases across domains; selected workflows transfer to OpenHarmony, run locally without remote services or login, and support deterministic assertions. At the July 20, 2026 snapshot, repositories span 1,156--10,048 GitHub stars and 8.1--141.2 production KLOC.

\begin{table*}[t]
\centering
\caption{Application clusters and scale. Android scale is GitHub stars (July 20, 2026)/production files/KLOC; target scale is Base files/LOC and functional points.}
\label{tab:application-scope}
\scriptsize
\setlength{\tabcolsep}{4.2pt}
\begin{tabular}{llllrrrr}
\toprule
Application & Domain & Version & License & Stars/files/KLOC & Base files & Base LOC & Points \\
\midrule
Amaze      & File management     & 3.11.2    & GPL-3.0    & 6,280/434/75.9   & 4  & 3,242 & 40 \\
Feeder     & RSS/Atom reading    & 2.21.1    & GPL-3.0    & 2,916/240/46.7   & 20 & 4,481 & 32 \\
Markor     & Markdown/to-do      & 2.16.1    & Apache-2.0 & 5,867/125/36.7   & 13 & 1,743 & 54 \\
MyExpenses & Personal finance   & 4.1.0.pre & GPL-3.0    & 1,156/760/141.2  & 15 & 3,390 & 35 \\
Notally    & Notes/checklists    & 6.2       & GPL-3.0    & 2,144/106/8.1    & 3  & 2,284 & 38 \\
Quillpad   & Markdown notes      & 1.5.12    & GPL-3.0    & 1,344/165/14.9   & 21 & 4,997 & 54 \\
UHabits    & Habit tracking      & 2.3.1     & GPL-3.0    & 10,048/162/20.3 & 27 & 4,467 & 48 \\
\bottomrule
\end{tabular}
\end{table*}

Each Base declares only the Hypium and Hamock test dependencies, and the artifact records source snapshots and Base commits. The benchmark contains seven application-level source contexts, each with one shared UI Base and ten independently completable Specs. The 70 Specs contain 301 scored functional points (median four per Spec; range 1--9). Multi-label dimensions include state change (68 Specs), branch or reversible behavior (56), persistence (55), external I/O (37), collection logic (37), cross-page synchronization or navigation (32), state machines (22), and local interaction (9).

The applications span file management, feed reading, note taking, personal finance, and habit tracking. Their UI Bases range from 1,743 to 4,997 physical LOC, describing scaffold scale. Within each application, the ten Specs reuse its navigation and domain context while requesting different coherent workflows. Section~\ref{sec:benchmark_evaluation} reports overall task outcomes alongside application-aware summaries.

Each released task records its Spec, provenance, UI Base revision, application identifiers, evaluator mapping, and fixture/reset procedure. Each Spec is scored only by its mapped Hypium methods. Every agent--model pairing starts from the public Spec and UI Base; canonical tests, logs, grader output, gold, and answer-bearing history remain outside its workspace. The artifact provides versioned tasks, evaluators, gold implementations, and run records for reconstructing the reported scores. Evaluated patches are applied to the corresponding UI Base revision, built, installed, launched, initialized, navigated, and scored at method level. Method-level results distinguish partial progress from complete Spec resolution and retain evidence when later methods do not execute.

\subsection{Construction Validation}
\label{sec:construction_validation}

Using the construction records above, the source-grounding audit links all 70 released Specs to Android source and runtime evidence. Automated inspection follows callbacks, resources, asynchronous paths, version effects, and fixture state. When static inspection cannot resolve a path, we exercise the source build and retain the ordered actions, UI trees, screenshots, and semantic outcomes.

One author and a mobile-application developer uninvolved in construction then review each Spec separately against this evidence. They check whether the stated workflow occurs in the source application, whether its clauses capture the important observable outcomes, and whether any OpenHarmony adaptation preserves a coherent user need. Both accept all 70 released Specs as authentic and reasonable: 58 directly reproduce every scored Android outcome, while 12 preserve the user need through a justified target-platform adaptation.

\begin{figure}[t]
\centering
\includegraphics[width=\columnwidth]{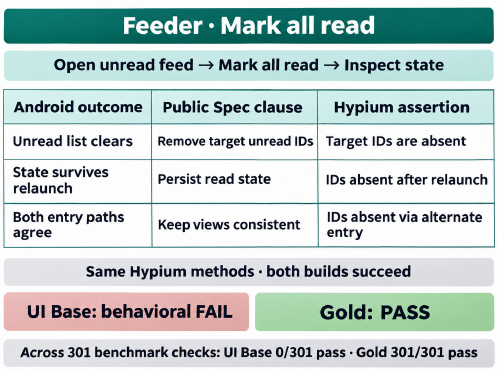}
\caption{A Feeder task links three observed Android outcomes to Spec clauses and Hypium checks. The same evaluator fails behaviorally on the UI Base and passes on gold.}
\label{fig:task-quality-checks}
\end{figure}

Using Claude Code with Claude Opus 4.8, we reviewed the action-to-assertion mappings for all 301 functional points against their Specs. An independent developer assisted with execution acceptance. For each mapping, the method drives the declared controls and checks the Spec-defined observable outcome, including a state transition, persistence effect, navigation result, collection mutation, validation result, or external effect.

All 70 tasks and 301 functional points satisfy Equation~\ref{eq:admission}. Both gold and the UI Base build for every task. Across three admission runs, all 301 \texttt{FAIL\_TO\_PASS} methods passed on gold (301/301) and failed behaviorally on the UI Base (0/301 passed). Every UI Base execution completes setup and navigation, reaches the declared control, performs the specified interaction, and then fails at the corresponding behavioral assertion.

Figure~\ref{fig:task-quality-checks} illustrates how the two audits meet. Android source and runtime observations support the selected Feeder workflow, the public Spec exposes its required outcomes, and separate Hypium assertions check collection mutation, persistence after relaunch, and agreement across entry paths. The same contract succeeds on gold and fails on the Base after reaching the application controls.
We also tested mutations that omit actions or state updates. Of 301 mutation--test pairs, 272 did not pass, including build and runtime failures, and 29 passed. The aggregate combines multiple failure modes. Acceptance of alternative valid implementations remains an open question.

\FloatBarrier

\section{Benchmark Evaluation}
\label{sec:benchmark_evaluation}

\subsection{Experimental Setup}

We evaluate GPT-5.6-Sol, GLM-5.2, MiniMax-M3, and Kimi-2.7 with OpenCode~\citep{opencode2026} and Pi~\citep{pi2026}. Both agents support all four models while representing complementary designs: OpenCode provides a feature-rich, integrated coding environment, whereas Pi adopts a minimal and extensible agent harness. We used OpenCode 1.17.20 and Pi 0.80.6 with medium reasoning effort and other settings left at their defaults. Agents could interact with the emulator and run their own tests. They chose when to stop, with no additional token or turn limits. Each pairing receives the same UI Base revision and Spec and attempts each of the 70 tasks once. We use OpenHarmony Command Line Tools 6.1.1 Release and an API 21 emulator. Each run may make at most three repair attempts after a compilation failure. We report non-cache input, cache input, output tokens, and wall-clock time per run. Before evaluation, we apply each archived patch to its original UI Base revision and run the same build and functional tests, keeping the task context and validation pipeline fixed across pairings.

Each run is scored by the functional points that pass; missing or unexecuted points are non-passing. Full requires every mapped functional point in a Spec to pass. This score covers the behavior exercised by those checks. Changes to shared routes or controls can affect other workflows outside that coverage. We assign each run one mutually exclusive outcome: no diff, build failure, compiled but not Full, or Full. Each diff-producing candidate that compiles runs all Hypium methods mapped to its Spec.

\subsection{Agent Evaluation Results}

Table~\ref{tab:agent-results} reports passed functional points, the candidate failure chain, and resource use. Its four outcomes mark successive stages: no diff stops before candidate creation, build failure stops during repair, compiled but incomplete yields a runnable candidate without complete behavior, and Full passes all mapped checks. This localizes failure at candidate production, build repair, or functional implementation.

\begin{table}[t]
\centering
\caption{Results on 70 Specs. ND/BF/TF gives no-diff/build-failure/compiled-but-incomplete counts. Points reports passes out of 301; Tokens/run gives non-cache/cache/output in millions. OC denotes OpenCode.}
\label{tab:agent-results}
\scriptsize
\setlength{\tabcolsep}{3pt}
\begin{tabular}{lrrrrr}
\toprule
Configuration & ND/BF/TF & Full & Points & Tokens/run & Sec. \\
\midrule
GPT-5.6-Sol / OC & 0/2/57 & \textbf{11} & \textbf{113 (37.5)} & 0.097/1.208/0.006 & 317.5 \\
GPT-5.6-Sol / Pi       & 5/5/53 & 7 & 97 (32.2) & 0.045/0.280/0.005 & 259.3 \\
\midrule
GLM-5.2 / OC & 0/0/67 & 3 & 53 (17.6) & 0.555/2.486/0.015 & 960.6 \\
GLM-5.2 / Pi       & 0/0/61 & 9 & 90 (29.9) & 0.450/1.602/0.016 & 788.6 \\
\midrule
MiniMax-M3 / OC & 1/0/61 & 8 & 62 (20.6) & 0.273/3.110/0.014 & 683.0 \\
MiniMax-M3 / Pi       & 3/3/59 & 5 & 55 (18.3) & 0.086/1.913/0.013 & 603.6 \\
\midrule
Kimi-2.7 / OC & 0/0/67 & 3 & 67 (22.3) & 0.075/1.807/0.011 & 431.6 \\
Kimi-2.7 / Pi       & 30/1/35 & 4 & 46 (15.3) & 0.108/1.058/0.010 & 343.2 \\
\bottomrule
\end{tabular}
\end{table}

Across 560 runs, 583/2,408 functional points pass (24.2\%) and 50/560 Specs are Full (8.9\%). The failure chain contains 39 no-diff runs, 11 build failures, 460 compiled but incomplete candidates, and 50 Full solutions. Although 510/521 diff-producing runs compile, most edits fail to realize the specified workflow and state effects. GPT-5.6-Sol/OpenCode performs best, passing 113/301 points (37.5\%) and resolving 11/70 Specs (15.7\%).

The 460 compiled-but-incomplete runs show that the dominant failure occurs after build, making functional execution the main discriminator among the evaluated candidates.

Macro and leave-one-application-out aggregation changes the pooled rates by at most 5.4 percentage points, indicating that the overall ordering is not driven by a single application cluster.

Application outcomes show the same behavioral gap. Feeder reaches 53.1\% of points and 32/80 Full runs, whereas MyExpenses reaches 9.6\% and one Full run; Quillpad reaches 33.6\% but only one Full run. Across applications, agents commonly implement an immediate action while missing propagation or persistence across pages, relaunches, files, or related entities.

Agent ordering depends on the model: GPT-5.6-Sol favors OpenCode, GLM-5.2 favors Pi, and MiniMax-M3 reverses the ordering, so the agent--model pairing is the appropriate comparison unit. Resource use likewise has no consistent association with functional-point rate in this matrix. The clearest harness-specific failure is Kimi-2.7/Pi, which produces no diff on 30 tasks while the same model edits every task with OpenCode.

\section{Discussion and Limitations}

\subsection{Implications}

\tool{} synthesizes linked behavioral assets: source tracing grounds the workflow, UI alignment provides the target interaction surface, the Spec defines functional outcomes, and Hypium with gold/Base admission makes them executable. Its construction unit is a complete target-native task package rather than translated interface code. Functional-point and Full rates distinguish partial UI responses from workflows whose later pages, relaunches, files, and related state changes also succeed.

The evaluation separates buildability from behavior: 510/521 edited projects compile, but only 50/560 runs satisfy every point. Agents either preserve a buildable UI Base while missing state propagation or stop before editing, so execution-based measurement is necessary. Model ordering reverses between OpenCode and Pi, and Kimi-2.7/Pi stops without editing in 30 runs, showing that the harness belongs in the reported configuration.

\subsection{Limitations}

\benchmark{} covers seven applications and UI Bases with ten independently completable Specs per application. Macro and LOAO summaries assess sensitivity to application weighting. The 560-run matrix contains one run per Spec and agent--model pairing, so the observed ordering describes this evaluation matrix. Repeated runs would be needed to assess ranking stability. Tasks focus on deterministic workflows and exclude account-dependent services and hardware paths. This study instantiates the paradigm only for Android-to-OpenHarmony; another setting requires source behavior evidence, a runnable target interaction surface, deterministic fixtures, and target-native tests. Generative-AI tools assisted language editing and figure-layout exploration; the authors verified all content.

\section{Conclusion}

When target-side histories are limited, \tool{} transfers observed Android behavior into an OpenHarmony UI Base, public Spec, Hypium evaluator, and gold implementation. \benchmark{} provides 70 Specs and 301 functional points across seven clusters. The best pairing passes 113/301 points and resolves 11/70 Specs; 510/521 edited projects compile, yet only 50/560 runs fully implement their Spec, exposing a gap between buildability and complete behavior.

\section*{Acknowledgments}
This work was supported by the National Natural Science Foundation of China (No. 62572024, 62502021), by the National Key Research and Development Program of China (No. 2024YFB4506300), by ``the Fundamental Research Funds for the Central Universities''.

\bibliography{references}

@inproceedings{jimenez2024swebench,
  author    = {Carlos E. Jimenez and John Yang and Alexander Wettig and Shunyu Yao and Kexin Pei and Ofir Press and Karthik Narasimhan},
  title     = {{SWE-bench}: Can Language Models Resolve Real-World {GitHub} Issues?},
  booktitle = {The Twelfth International Conference on Learning Representations},
  year      = {2024},
  url       = {https://openreview.net/forum?id=VTF8yNQM66}
}

@inproceedings{yang2025swebenchmm,
  author    = {John Yang and Carlos E. Jimenez and Alexander Wettig and Kilian Lieret and Shunyu Yao and Karthik Narasimhan and Ofir Press},
  title     = {{SWE-bench Multimodal}: Do {AI} Systems Generalize to Visual Software Domains?},
  booktitle = {The Thirteenth International Conference on Learning Representations},
  year      = {2025},
  url       = {https://openreview.net/forum?id=riTiq3i21b}
}

@inproceedings{mundler2024swtbench,
  author    = {Niels M{\"u}ndler and Mark Niklas M{\"u}ller and Jingxuan He and Martin Vechev},
  title     = {{SWT-Bench}: Testing and Validating Real-World Bug-Fixes with Code Agents},
  booktitle = {Advances in Neural Information Processing Systems},
  volume    = {37},
  year      = {2024},
  doi       = {10.52202/079017-2601},
  url       = {https://proceedings.neurips.cc/paper_files/paper/2024/hash/94f093b41fc2666376fb1f667fe282f3-Abstract-Conference.html}
}

@inproceedings{vergopoulos2025automated,
  author    = {Konstantinos Vergopoulos and Mark Niklas M{\"u}ller and Martin Vechev},
  title     = {Automated Benchmark Generation for Repository-Level Coding Tasks},
  booktitle = {Proceedings of the 42nd International Conference on Machine Learning},
  series    = {Proceedings of Machine Learning Research},
  volume    = {267},
  pages     = {61240--61265},
  year      = {2025},
  url       = {https://proceedings.mlr.press/v267/vergopoulos25a.html}
}

@inproceedings{rawles2024androidworld,
  author    = {Christopher Rawles and Sarah Clinckemaillie and Yifan Chang and Jonathan Waltz and Gabrielle Lau and Marybeth Fair and Alice Li and William Bishop and Wei Li and Folawiyo Campbell-Ajala and Daniel Toyama and Robert Berry and Divya Tyamagundlu and Timothy Lillicrap and Oriana Riva},
  title     = {{AndroidWorld}: A Dynamic Benchmarking Environment for Autonomous Agents},
  booktitle = {The Thirteenth International Conference on Learning Representations},
  year      = {2025},
  url       = {https://openreview.net/forum?id=ryTp3f-0-}
}

@article{zheng2026arktrans,
  author  = {Kunwu Zheng and Pengyu Xue and Zhen Yang and Xiran Lyu and Peishi Lai and Mengying Zhao and Yutian Tang and Huizhi Zhang and Xianhang Li and Linhao Wu and Chengyi Wang},
  title   = {Porting Declarative {UI} to {HarmonyOS}: A Heuristic-Guided {LLM} Approach},
  journal = {arXiv preprint arXiv:2606.07085},
  year    = {2026},
  doi     = {10.48550/arXiv.2606.07085},
  url     = {https://arxiv.org/abs/2606.07085}
}

@article{zhou2024declarui,
  author  = {Ting Zhou and Yanjie Zhao and Xinyi Hou and Xiaoyu Sun and Kai Chen and Haoyu Wang},
  title   = {{DeclarUI}: Bridging Design and Development with Automated Declarative {UI} Code Generation},
  journal = {Proceedings of the ACM on Software Engineering},
  volume  = {2},
  number  = {FSE},
  pages   = {219--241},
  year    = {2025},
  doi     = {10.1145/3715726},
  url     = {https://doi.org/10.1145/3715726}
}

@inproceedings{ran2026appforge,
  author    = {Dezhi Ran and Yuan Cao and Mengzhou Wu and Simin Chen and Yuzhe Guo and Jun Ren and Zihe Song and Hao Yu and Jialei Wei and Linyi Li and Wei Yang and Baishakhi Ray and Tao Xie},
  title     = {{AppForge}: From Assistant to Independent Developer---Are {GPTs} Ready for Software Development?},
  booktitle = {The Fourteenth International Conference on Learning Representations},
  year      = {2026},
  url       = {https://openreview.net/forum?id=XrP8dp1rCg}
}

@inproceedings{zhou2026featurebench,
  author    = {Qixing Zhou and Jiacheng Zhang and Haiyang Wang and Rui Hao and Jiahe Wang and Minghao Han and Yuxue Yang and Shuzhe Wu and Feiyang Pan and Lue Fan and Dandan Tu and Zhaoxiang Zhang},
  title     = {{FeatureBench}: Benchmarking Agentic Coding for Complex Feature Development},
  booktitle = {The Fourteenth International Conference on Learning Representations},
  year      = {2026},
  url       = {https://openreview.net/forum?id=41xrZ3uGuI}
}

@article{xie2026arkeval,
  author  = {Bang Xie and Senjian Zhang and Zhiyuan Peng and Wei Chen and Chenhao Ying and Yuan Luo},
  title   = {{ArkEval}: Benchmarking and Evaluating Automated Code Repair for {ArkTS}},
  journal = {arXiv preprint arXiv:2602.08866},
  year    = {2026},
  doi     = {10.48550/arXiv.2602.08866},
  url     = {https://arxiv.org/abs/2602.08866}
}

@inproceedings{lin2025haprepair,
  author    = {Zhihao Lin and Mingyi Zhou and Wei Ma and Chi Chen and Yun Yang and Jun Wang and Chunming Hu and Li Li},
  title     = {{HapRepair}: Learn to Repair {OpenHarmony} Apps},
  booktitle = {Companion Proceedings of the 33rd ACM International Conference on the Foundations of Software Engineering},
  pages     = {319--330},
  year      = {2025},
  publisher = {Association for Computing Machinery},
  doi       = {10.1145/3696630.3728556},
  url       = {https://doi.org/10.1145/3696630.3728556}
}

@article{li2026openharmonybench,
  author  = {Li Li and Han Hu and Tianjian Zhang and Xin Peng and Fangzhu Mao and Qingyu Zhang and Xiaoheng Xie and Zhongmin Tang and Zhihao Lin and Haolin Ruan and Miaomiao Dong and Liuchuan Zhu and Yue Li and Chi Chen and Wenkang Zhong and Mingfei Zhang and Yang Yu and Bo Sun and Chaorui Zhang and Weixi Zhang and Wei Han and Bo Bai and Kui Liu and Gang Fan and Siru Liu and Jiaqian Zhou and Jiali Sun and Yunbiao Dong and Wenhao Zhong and Yunhong Xu},
  title   = {{OpenHarmony Bench}: Evaluating {LLMs} and Coding Agents on {OpenHarmony} App Development},
  journal = {arXiv preprint arXiv:2608.16022},
  year    = {2026},
  doi     = {10.48550/arXiv.2608.16022},
  url     = {https://arxiv.org/abs/2608.16022}
}

@inproceedings{hu2023papt,
  author    = {Hu, Han and Zhan, Haolan and Huang, Yujin and Liu, Di},
  title     = {Pairwise {GUI} Dataset Construction Between {Android} Phones and Tablets},
  booktitle = {Advances in Neural Information Processing Systems},
  volume    = {36},
  pages     = {59860--59872},
  year      = {2023},
  doi       = {10.52202/075280-2615},
  url       = {https://doi.org/10.52202/075280-2615}
}

@article{hu2024phonetotv,
  author    = {Hu, Han and Dong, Ruiqi and Grundy, John and Nguyen, Thai Minh and Liu, Huaxiao and Chen, Chunyang},
  title     = {Automated Mapping of Adaptive App {GUIs} from Phones to {TVs}},
  journal   = {ACM Transactions on Software Engineering and Methodology},
  volume    = {33},
  number    = {2},
  articleno = {47},
  numpages  = {31},
  pages     = {1--31},
  year      = {2024},
  doi       = {10.1145/3631968},
  url       = {https://doi.org/10.1145/3631968}
}

@article{hu2024delm,
  author    = {Hu, Han and Wang, Han and Dong, Ruiqi and Chen, Xiao and Chen, Chunyang},
  title     = {Enhancing {GUI} Exploration Coverage of {Android} Apps with Deep Link-Integrated {Monkey}},
  journal   = {ACM Transactions on Software Engineering and Methodology},
  volume    = {33},
  number    = {6},
  articleno = {163},
  numpages  = {31},
  pages     = {1--31},
  year      = {2024},
  doi       = {10.1145/3664810},
  url       = {https://doi.org/10.1145/3664810}
}

@article{peng2026playcoder,
  author  = {Zhiyuan Peng and Wei Tao and Xin Yin and Chenhao Ying and Yuan Luo and Yiwen Guo},
  title   = {{PlayCoder}: Making {LLM}-Generated {GUI} Code Playable},
  journal = {arXiv preprint arXiv:2604.19742},
  year    = {2026},
  doi     = {10.48550/arXiv.2604.19742},
  url     = {https://arxiv.org/abs/2604.19742}
}

@article{tian2026swebenchmobile,
  author  = {Muxin Tian and Zhe Wang and Blair Yang and Zhenwei Tang and Kunlun Zhu and Honghua Dong and Hanchen Li and Xinni Xie and Guangjing Wang and Jiaxuan You},
  title   = {{SWE-Bench Mobile}: Can Large Language Model Agents Develop Industry-Level Mobile Applications?},
  journal = {arXiv preprint arXiv:2602.09540},
  year    = {2026},
  doi     = {10.48550/arXiv.2602.09540},
  url     = {https://arxiv.org/abs/2602.09540}
}

@article{fakorede2026mobiledev,
  author  = {Moshood A. Fakorede and Krishna Upadhyay and A. B. Siddique and Umar Farooq},
  title   = {{MobileDev-Bench}: A Comprehensive Benchmark for Evaluating Language Models on Mobile Application Development},
  journal = {arXiv preprint arXiv:2603.24946},
  year    = {2026},
  doi     = {10.48550/arXiv.2603.24946},
  url     = {https://arxiv.org/abs/2603.24946}
}

@inproceedings{badertdinov2025swerebench,
  author    = {Ibragim Badertdinov and Alexander Golubev and Maksim Nekrashevich and Anton Shevtsov and Simon Karasik and Andrei Andriushchenko and Maria Trofimova and Daria Litvintseva and Boris Yangel},
  title     = {{SWE-rebench}: An Automated Pipeline for Task Collection and Decontaminated Evaluation of Software Engineering Agents},
  booktitle = {Advances in Neural Information Processing Systems},
  volume    = {38},
  year      = {2025},
  url       = {https://arxiv.org/abs/2505.20411}
}

@article{aleithan2024swebenchplus,
  author  = {Reem Aleithan and Haoran Xue and Mohammad Mahdi Mohajer and Elijah Nnorom and Gias Uddin and Song Wang},
  title   = {{SWE-Bench+}: Enhanced Coding Benchmark for {LLMs}},
  journal = {arXiv preprint arXiv:2410.06992},
  year    = {2024},
  doi     = {10.48550/arXiv.2410.06992},
  url     = {https://arxiv.org/abs/2410.06992}
}

@article{li2023openharmonyroadmap,
  author  = {Li Li and Xiang Gao and Hailong Sun and Chunming Hu and Carolyn Sun and Haoyu Wang and Haipeng Cai and Ting Su and Xiapu Luo and Tegawend{\'e} F. Bissyand{\'e} and Jacques Klein and John Grundy and Tao Xie and Haibo Chen and Huaimin Wang},
  title   = {Software Engineering for {OpenHarmony}: A Research Roadmap},
  journal = {ACM Computing Surveys},
  volume  = {58},
  number  = {2},
  pages   = {1--36},
  year    = {2025},
  doi     = {10.1145/3720538},
  url     = {https://doi.org/10.1145/3720538}
}

@inproceedings{wang2026arkrepobench,
  author    = {Yanlin Wang and Bowen Zhang and Yanli Wang and Daya Guo and Terry Yue Zhuo and Jiachi Chen and Mingwei Liu and Xingong Zhang and Zibin Zheng},
  title     = {{ArkRepoBench}: A Repository-Level Code Completion Benchmark for {HarmonyOS} Development},
  booktitle = {Findings of the Association for Computational Linguistics: ACL 2026},
  pages     = {19409--19429},
  year      = {2026},
  publisher = {Association for Computational Linguistics},
  doi       = {10.18653/v1/2026.findings-acl.969},
  url       = {https://aclanthology.org/2026.findings-acl.969/}
}

@misc{huawei2026harmonyos7,
  author       = {{Huawei}},
  title        = {{HDC 2026 Showcases a Thriving HarmonyOS Ecosystem}},
  howpublished = {Huawei News, \url{https://www.huawei.com/cn/news/2026/6/harmonyos7-beta}},
  year         = {2026},
  note         = {Accessed July 20, 2026}
}

@misc{openharmonyhypium,
  author       = {{OpenHarmony Project}},
  title        = {{arkXtest} User Guide},
  howpublished = {OpenHarmony documentation, \url{https://gitee.com/openharmony/docs}},
  year         = {2026},
  note         = {Accessed July 16, 2026}
}

@inproceedings{trivedi2024appworld,
  author    = {Harsh Trivedi and Tushar Khot and Mareike Hartmann and Ruskin Manku and Vinty Dong and Edward Li and Shashank Gupta and Ashish Sabharwal and Niranjan Balasubramanian},
  title     = {{AppWorld}: A Controllable World of Apps and People for Benchmarking Interactive Coding Agents},
  booktitle = {Proceedings of the 62nd Annual Meeting of the Association for Computational Linguistics (Volume 1: Long Papers)},
  pages     = {16022--16076},
  year      = {2024},
  publisher = {Association for Computational Linguistics},
  doi       = {10.18653/v1/2024.acl-long.850},
  url       = {https://aclanthology.org/2024.acl-long.850/}
}

@inproceedings{peng2026repogenesis,
  author    = {Zhiyuan Peng and Xin Yin and Pu Zhao and Fangkai Yang and Lu Wang and Ran Jia and Xu Chen and Qingwei Lin and Saravan Rajmohan and Dongmei Zhang},
  title     = {{RepoGenesis}: Benchmarking End-to-End Microservice Generation from Readme to Repository},
  booktitle = {Proceedings of the 64th Annual Meeting of the Association for Computational Linguistics (Volume 1: Long Papers)},
  pages     = {9161--9189},
  year      = {2026},
  publisher = {Association for Computational Linguistics},
  doi       = {10.18653/v1/2026.acl-long.415},
  url       = {https://aclanthology.org/2026.acl-long.415/}
}

@inproceedings{son2026androidbuild,
  author    = {Ha Min Son and Huan Ren and Xin Liu and Zhe Zhao},
  title     = {Automating {Android} Build Repair: Bridging the Reasoning--Execution Gap in {LLM} Agents with Domain-Specific Tools},
  booktitle = {Proceedings of the 19th Conference of the European Chapter of the Association for Computational Linguistics (Volume 1: Long Papers)},
  pages     = {4169--4189},
  year      = {2026},
  publisher = {Association for Computational Linguistics},
  doi       = {10.18653/v1/2026.eacl-long.195},
  url       = {https://aclanthology.org/2026.eacl-long.195/}
}

@inproceedings{lin2025webuibench,
  author    = {Zhiyu Lin and Zhengda Zhou and Zhiyuan Zhao and Tianrui Wan and Yilun Ma and Junyu Gao and Xuelong Li},
  title     = {{WebUIBench}: A Comprehensive Benchmark for Evaluating Multimodal Large Language Models in {WebUI}-to-Code},
  booktitle = {Findings of the Association for Computational Linguistics: ACL 2025},
  pages     = {15780--15797},
  year      = {2025},
  publisher = {Association for Computational Linguistics},
  doi       = {10.18653/v1/2025.findings-acl.815},
  url       = {https://aclanthology.org/2025.findings-acl.815/}
}

@inproceedings{liu2026webcoderbench,
  author    = {Chenxu Liu and Yingjie Fu and Wei Yang and Ying Zhang and Tao Xie},
  title     = {{WebCoderBench}: Benchmarking Web Application Generation with Comprehensive and Interpretable Evaluation Metrics},
  booktitle = {Proceedings of the 64th Annual Meeting of the Association for Computational Linguistics (Volume 1: Long Papers)},
  pages     = {11632--11666},
  year      = {2026},
  publisher = {Association for Computational Linguistics},
  doi       = {10.18653/v1/2026.acl-long.535},
  url       = {https://aclanthology.org/2026.acl-long.535/}
}

@article{he2026arktscodesearch,
  author  = {Yulong He and Artem Ermakov and Sergey Kovalchuk and Artem Aliev and Dmitry Shalymov},
  title   = {{ArkTS-CodeSearch}: A Open-Source {ArkTS} Dataset for Code Retrieval},
  journal = {arXiv preprint arXiv:2602.05550},
  year    = {2026},
  doi     = {10.48550/arXiv.2602.05550},
  url     = {https://arxiv.org/abs/2602.05550}
}

@article{erkus2026arktsgeneration,
  author  = {Ekin Can Erku{\c{s}} and Cansen {\c{C}}a{\u{g}}layan Y{\i}lmaz and Mustafa Umut Demirezen},
  title   = {{ArkTS} Code Generation: A Comprehensive Evaluation with Large Language Models},
  journal = {Empirical Software Engineering},
  volume  = {31},
  number  = {4},
  year    = {2026},
  note    = {Article 109},
  doi     = {10.1007/s10664-026-10844-0},
  url     = {https://doi.org/10.1007/s10664-026-10844-0}
}

@inproceedings{chen2025arkanalyzer,
  author    = {Haonan Chen and Daihang Chen and Yizhuo Yang and Lingyun Xu and Liang Gao and Mingyi Zhou and Chunming Hu and Li Li},
  title     = {{ArkAnalyzer}: The Static Analysis Framework for {OpenHarmony}},
  booktitle = {2025 IEEE/ACM 47th International Conference on Software Engineering: Software Engineering in Practice (ICSE-SEIP)},
  pages     = {136--147},
  year      = {2025},
  publisher = {IEEE},
  doi       = {10.1109/ICSE-SEIP66354.2025.00018},
  url       = {https://doi.org/10.1109/ICSE-SEIP66354.2025.00018}
}

@article{chen2026hapflow,
  author  = {Haonan Chen and Mingyi Zhou and Yanjie Zhao and Li Li},
  title   = {{HapFlow}: The Taint Analysis Framework for {OpenHarmony} Apps},
  journal = {ACM Transactions on Software Engineering and Methodology},
  year    = {2026},
  doi     = {10.1145/3793863},
  url     = {https://doi.org/10.1145/3793863}
}

@article{lin2026cangjie,
  author  = {Zhihao Lin and Zhaofeng Liu and Mingyi Zhou and Zihan Huang and Chi Chen and Wei Ma and Li Li},
  title   = {Effective Fine-tuning for Low-resource Languages: A Case Study of {Cangjie}},
  journal = {Empirical Software Engineering},
  volume  = {31},
  number  = {6},
  year    = {2026},
  note    = {Article 150},
  doi     = {10.1007/s10664-026-10878-4},
  url     = {https://doi.org/10.1007/s10664-026-10878-4}
}

@inproceedings{chen2024harmonyguittest,
  author    = {Yige Chen and Sinan Wang and Yida Tao and Yepang Liu},
  title     = {Model-Based {GUI} Testing for {HarmonyOS} Apps},
  booktitle = {Proceedings of the 39th IEEE/ACM International Conference on Automated Software Engineering},
  pages     = {2411--2414},
  year      = {2024},
  publisher = {Association for Computing Machinery},
  doi       = {10.1145/3691620.3695364},
  url       = {https://doi.org/10.1145/3691620.3695364}
}

@inproceedings{liu2025haptest,
  author    = {Farong Liu and Mingyi Zhou and Yakun Zhang and Ting Su and Bo Sun and Jacques Klein and Xiang Gao and Li Li},
  title     = {{HapTest}: The Dynamic Analysis Framework for {OpenHarmony}},
  booktitle = {Companion Proceedings of the 33rd ACM International Conference on the Foundations of Software Engineering},
  pages     = {422--431},
  year      = {2025},
  publisher = {Association for Computing Machinery},
  doi       = {10.1145/3696630.3728565},
  url       = {https://doi.org/10.1145/3696630.3728565}
}

@inproceedings{gong2024uitrans,
  author    = {Lina Gong and Chen Wang and Di Cui and Yujun Huang and Mingqiang Wei},
  title     = {{UITrans}: Seamless {UI} Translation from {Android} to {HarmonyOS}},
  booktitle = {Proceedings of the 16th International Conference on Internetware},
  pages     = {142--146},
  year      = {2025},
  publisher = {Association for Computing Machinery}
}

@misc{opencode2026,
  author       = {{OpenCode Project}},
  title        = {{OpenCode}: The Open Source {AI} Coding Agent},
  howpublished = {Software repository, \url{https://github.com/anomalyco/opencode}},
  year         = {2026},
  note         = {Accessed July 18, 2026}
}

@misc{pi2026,
  author       = {{Pi Project}},
  title        = {{Pi} Agent Harness},
  howpublished = {Software repository, \url{https://github.com/earendil-works/pi}},
  year         = {2026},
  note         = {Accessed July 18, 2026}
}

\end{document}